\documentclass[conference,letterpaper]{IEEEtran}
\IEEEoverridecommandlockouts
\usepackage[T1]{fontenc}
\usepackage[scaled=0.96]{helvet}
\usepackage{graphicx,amsmath,booktabs,array,tabularx,url,cite,multirow}
\usepackage{kotex}
\usepackage{capt-of}
\usepackage{stfloats}
\usepackage[hidelinks]{hyperref}
\hypersetup{pdftitle={KPG193-cem: A Synthetic Korean Power Grid Test System for Capacity Expansion Modeling},
pdfauthor={Geonho Song, Geon Roh, Jip Kim},
pdfsubject={Synthetic Korean grid data for capacity expansion and operational studies},
pdfkeywords={synthetic power grids, capacity expansion planning, power-system operation, energy storage, open datasets}}

\graphicspath{{figures/}}
\newcommand{\paperTableStyle}{\sffamily\fontsize{8}{10}\selectfont\renewcommand{\arraystretch}{1.12}\setlength{\tabcolsep}{5pt}\setlength{\heavyrulewidth}{0.6pt}\setlength{\lightrulewidth}{0.35pt}}

\makeatletter

\renewcommand{\@IEEEfigurecaptionsepspace}{\vskip4pt\relax}
\let\kpg@originalmakecaption\@makecaption
\long\def\@makecaption#1#2{%
  \ifx\@captype\@IEEEtablestring
    \footnotesize\bgroup\par\centering
    \@IEEEtabletopskipstrut{\normalfont\footnotesize #1.\nobreakspace\scshape #2}\par
    \addvspace{0.5\baselineskip}\egroup\@IEEEtablecaptionsepspace
  \else\kpg@originalmakecaption{#1}{#2}\fi}
\makeatother

\begin{document}
\bstctlcite{IEEEBSTcontrol}

\title{\texttt{KPG193-cem}: A Synthetic Korean Power Grid\\Test System for Capacity Expansion Modeling
\thanks{This work was supported by National Research Foundation of Korea (NRF) grant funded by the Korean government (MSIT) (No. RS-2023-00210018) and KENTECH Research Grant (202300008A), and the AGM Center.
*Corresponding author: Jip Kim (e-mail: \href{mailto:jipkim@kentech.ac.kr}{jipkim@kentech.ac.kr}).}}

\author{\IEEEauthorblockN{Geonho Song\textsuperscript{1}, Geon Roh\textsuperscript{1}, Jip Kim\textsuperscript{1,*}}
\IEEEauthorblockA{
\textsuperscript{1}\textit{AGM Center, Korea Institute of Energy Technology (KENTECH), Naju, Korea}}}

\maketitle
\pagestyle{plain}\thispagestyle{plain}
\raggedbottom

\begin{abstract}
Accommodating the rising electricity demand requires an analytical framework for evaluating various grid enhancement options.
This paper presents \texttt{KPG193-cem}, an open-source extension of the synthetic Korean transmission system \texttt{KPG193}.
Integrating the 11th Basic Plan for Long-Term Electricity Supply and Demand with associated transmission plans, we construct a \textit{reference expansion pathway} with 193 buses for 2024--2038, with hourly load and renewable profiles and unit commitment schedules.
The annual reference grids are assessed using daily network-constrained unit commitment and hourly AC optimal power flow. 
We demonstrate this pathway by evaluating annual renewable curtailment and comparing operations with and without additional battery energy storage systems.
Furthermore, the dataset provides bus-level candidate generation and energy storage parameters, investment costs, and build limits for exploring \textit{alternative expansion pathways}, which we illustrate by comparing expansion portfolios under different nuclear construction lead times.
Ultimately, \texttt{KPG193-cem} enables researchers to evaluate policy designs and test expansion algorithms using the reference pathway as a standardized benchmark.
\end{abstract}


\section{Introduction}

The recent surge in electricity demand, driven by the growth of AI data centers and industrial electrification, highlights the significance of a prudent power system expansion pathway. 
Accommodating this large-scale load growth, while keeping the grid affordable, secure and sustainable, requires exploring diverse options, including timely generation and transmission expansion, and the procurement of flexible resources.
However, the lack of a detailed, open-source grid baseline restricts such research and limits reproducible, multi-stakeholder discussions.
Thus, there is a growing need for publicly available grid models and datasets that can serve as a common benchmark for power system planning and future operation studies.

Korea has a sequential, centralized power system planning process conducted every two years over a 15-year horizon: 1) the government first establishes long-term demand forecasts and generation expansion plans, then 2) KEPCO, the sole transmission and distribution utility, develops a transmission expansion plan aligned to the 11th BPESD.
The 11th Basic Plan for Long-Term Electricity Supply and Demand (11th BPESD), finalized in 2025, outlines demand forecasts and generation plans through 2038, incorporating new load growth from semiconductor clusters, data centers, and electrification \cite{bpesd11}.
Subsequently, the 11th Long-Term Plan for Transmission and Substation Equipment (11th LPTSE) specifies the transmission upgrades required to interconnect planned generators and serve load \cite{kepco11Transmission}.
These centralized plans offer a basis for constructing future network models.

We introduce \texttt{KPG193-cem} by extending \texttt{KPG193} \cite{song2025kpg193}, an open-source Korean synthetic test system, to support power system planning and future operation studies.
We construct a \textit{reference expansion pathway} that represents the planned generation and transmission developments in the 11th BPESD and LPTSE within the \texttt{KPG193} network, subject to data availability and modeling assumptions.
The dataset also specifies bus-level candidate facilities with their relevant parameters to explore \textit{alternative expansion pathways}.
Using capacity expansion models (CEMs), researchers can derive alternative expansion pathways and benchmark their asset portfolios and operational performance against the reference pathway.

The main contributions of this paper are threefold: 
\begin{itemize}
    \item \textbf{Development of \texttt{KPG193-cem}}: We introduce an open-source dataset for long-term planning and operation studies, encompassing both a reference expansion pathway based on government plans and bus-level inputs for exploring alternative expansion pathways.
    \item \textbf{Reference Expansion Pathway}: Based on the 11th BPESD and LPTSE, we construct annual reference grids with 193 buses for 2024--2038, assess their operational feasibility using Network-constrained Unit Commitment (NCUC) and AC Optimal Power Flow (ACOPF), and provide hourly profiles with unit commitment schedules.
    \item \textbf{Alternative Expansion Pathways}: We provide bus-level candidate facility inputs to enable comparative CEM studies, demonstrated through a case study on the impact of nuclear construction lead times.
\end{itemize}

\section{Dataset Construction}

The 11th BPESD and LPTSE specify capacity additions, retirements, and transmission projects by year.
We construct the reference expansion pathway for 2024--2038 by mapping these planned changes onto \texttt{KPG193}.
Each annual reference grid represents the year-end system and is provided as a MATPOWER case \cite{matpowerManual80}.
Hourly demand and renewable profiles accompany each grid.
For alternative expansion pathways, we provide candidate generation and energy storage projects with siting limits and costs for capacity expansion models.

\begin{figure*}[!t]
\centering\includegraphics[width=\textwidth]{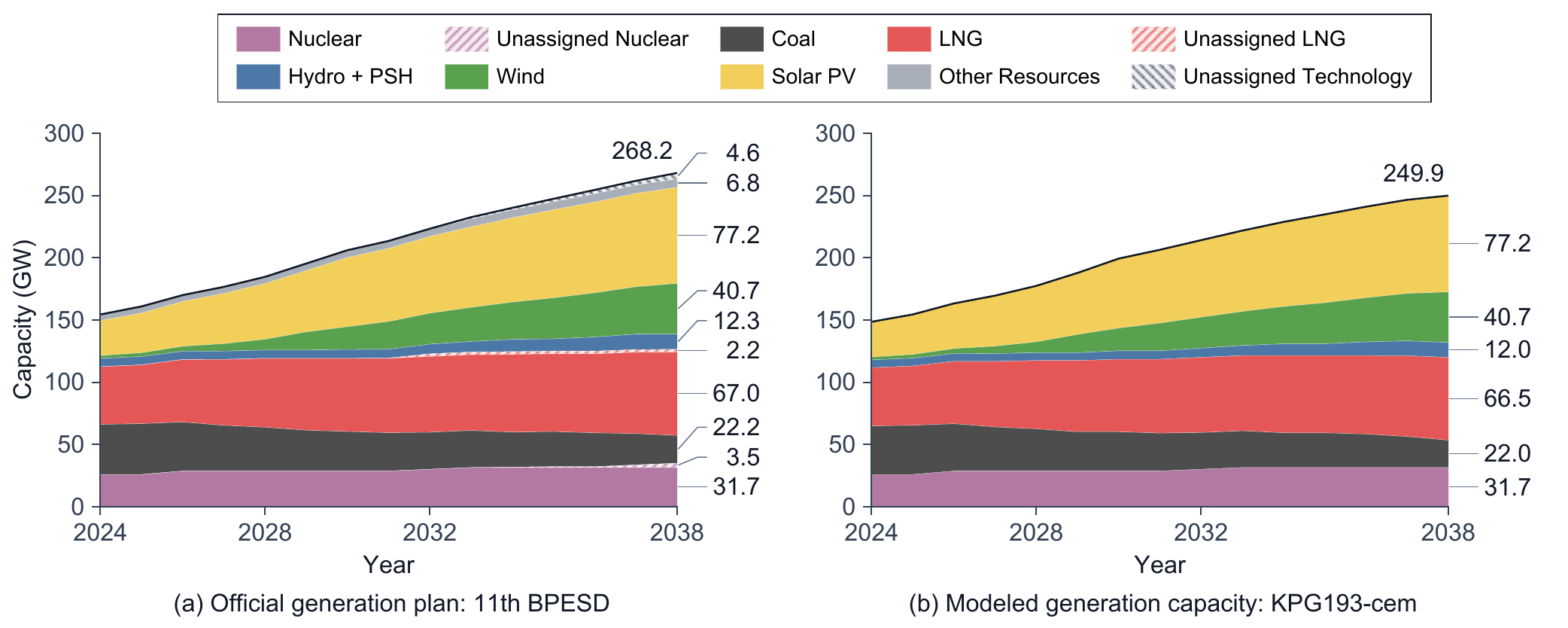}
\caption{Year-end generation capacities for 2024--2038: (a) official generation plan under the 11th BPESD and (b) corresponding capacities modeled in the \texttt{KPG193-cem} reference expansion pathway. Numbers on the right denote 2038 capacities in GW.}
\label{fig:national-capacity-comparison}
\end{figure*}

Figure~\ref{fig:national-capacity-comparison} compares generation capacities in the 11th BPESD \cite{bpesd11} and the reference expansion pathway.
\textit{Unassigned Nuclear} and \textit{Unassigned LNG} represent planned capacities with specified generation technologies but no assigned sites, totaling 3.5 and 2.2~GW, respectively.
\textit{Unassigned Technology} comprises 4.6~GW for which neither the technology nor the site has been specified: 3.1~GW with deferred technology selection and 1.5~GW for carbon-free market procurement.
Excluding these unassigned capacities, we map centrally dispatched conventional generation units on the mainland to \texttt{KPG193} \cite{song2025kpg193}.

\begin{figure}[!t]
\centering\includegraphics[width=\columnwidth]{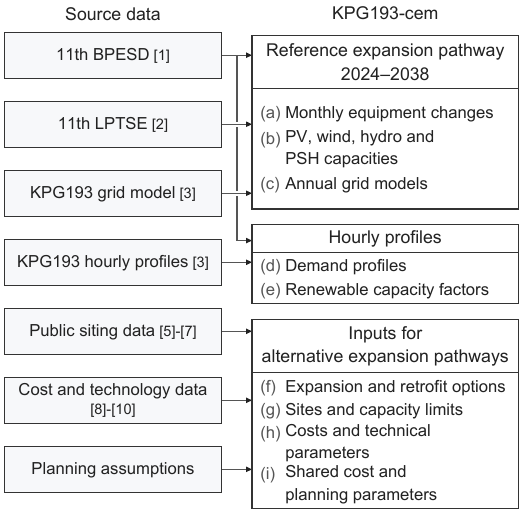}
  \caption{Sources and main data components of KPG193-cem.}
\label{fig:kpg193-cem-framework}
\end{figure}

Figure~\ref{fig:kpg193-cem-framework} shows how the source data are used to construct \texttt{KPG193-cem}.
We compile the BPESD unit addition and retirement schedules into the monthly equipment-change records (a).
For the bus-level capacities (b), we distribute the annual solar photovoltaic (PV) and wind capacities of the reference expansion pathway using the regional shares of \texttt{KPG193}.
The 11th LPTSE provides AC and HVDC projects and their commissioning schedules \cite{kepco11Transmission}.
We map these projects onto the \texttt{KPG193} network and add them to the monthly records.
Combining these changes with the bus-level capacity allocations produces the 193-bus year-end reference grids (c).

Hourly inputs are derived from the profiles published with \texttt{KPG193} \cite{song2025kpg193}.
We scale the demand profiles (d) to the projected summer peaks for March--September and winter peaks for October--February.
Bus-level solar and wind capacity factors (e), multiplied by the bus-level capacities in Fig.~\ref{fig:kpg193-cem-framework}(b), give hourly renewable availability.
Full-year daily NCUC runs produced feasible schedules for all 15 annual grids; hourly ACOPF was then run with the NCUC commitment states held fixed.
We provide the resulting unit commitment schedules.

Furthermore, \texttt{KPG193-cem} enables users to derive alternative expansion pathways through CEM inputs.
We provide asset expansion and co-firing retrofit options (f) alongside bus-level candidate build limits (g), separately categorizing projects from the 11th BPESD and additional candidate builds beyond the plan.
For the additional candidates: 1) potential sites for new liquefied natural gas (LNG) and nuclear plants are screened by applying the methodology in \cite{vernon2023gridcerf} to Korean geospatial data; 2) bus-level installation potentials for solar and onshore wind are calculated from suitable land areas and technology-specific capacity densities \cite{maclaurin2019rev}; and 3) candidate sites for battery energy storage systems (BESS) are mapped to \texttt{KPG193} buses based on the target substations from the Korean ESS central contract market tender \cite{kpx2025essTender}

\begin{figure*}[!t]
\centering\includegraphics[width=\textwidth]{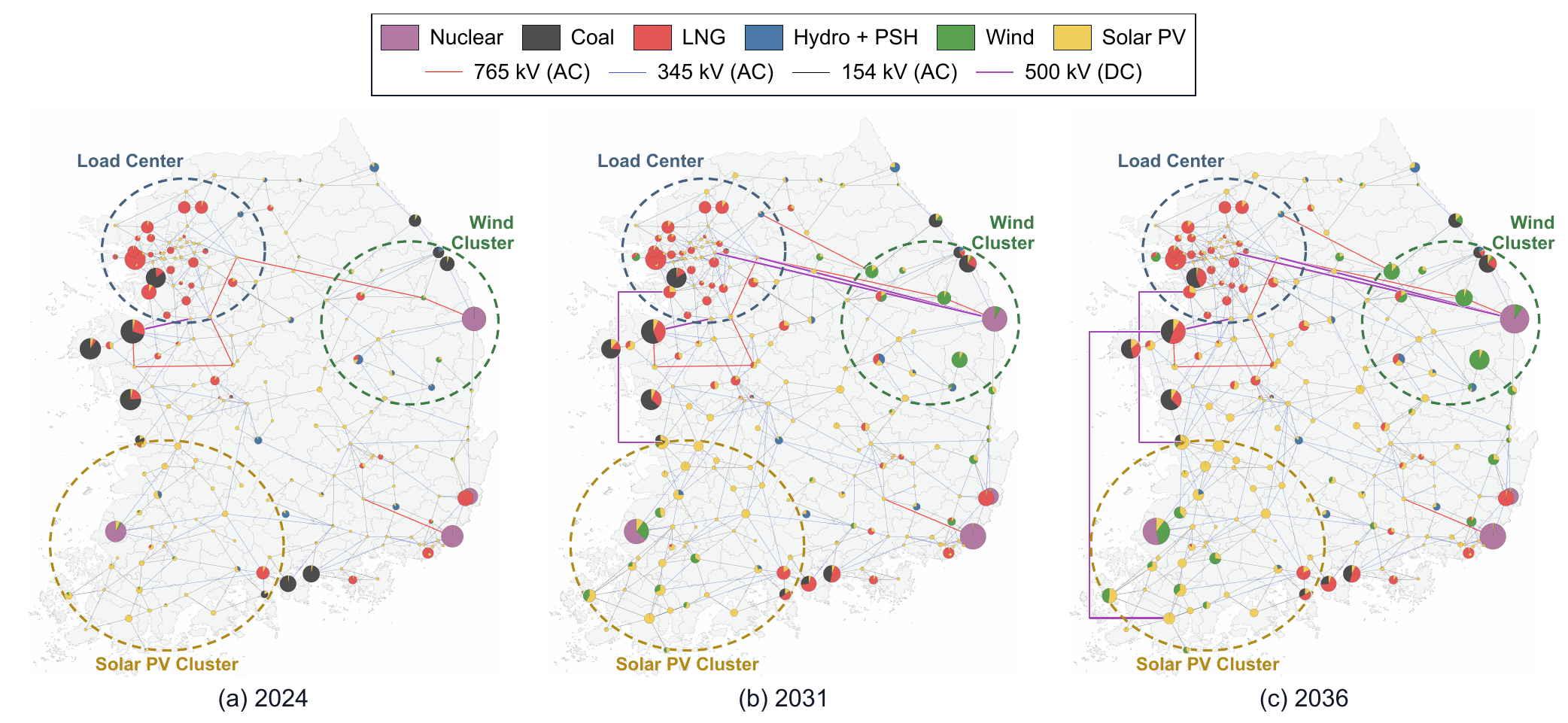}
\caption{Annual reference grids in (a) 2024, (b) 2031, and (c) 2036.
Pie sectors show the installed generation-capacity mix at each bus, and pie areas indicate total capacity, with a minimum symbol size for visibility.
Line colors distinguish AC voltage levels and HVDC links.}
\label{fig:reference-topology}
\end{figure*}

The candidate cost and technical specifications (h) include construction, fixed operation and maintenance (O\&M) and operating costs, lifetimes, and generator unit commitment (UC) parameters.
Generator capital cost data are sourced from a Korean levelized cost of energy study \cite{moon2025lcoe}, while BESS costs and technology lifetimes are adopted from the NREL 2024 Annual Technology Baseline (ATB) \cite{nrel2024atb}.
Regional land cost disparities are captured by aggregating official land prices from the governmental geospatial platform \cite{vworldLandCharacteristics} by bus to derive land cost multipliers, applied to the land portion of construction costs.
Candidate generator operating parameters are mapped to those of planned or existing units of the same technology so that expansion results can be directly fed into operational simulations.
The dataset also includes candidate lead times, deployment limits, and global financial and planning parameters (i), allowing users to customize modeling assumptions when evaluating alternative pathways.
Profiles, candidate inputs, and equipment-change records are supplied as comma-separated values with consistent bus and generator identifiers.
Conversion tools export the planning inputs to GenX \cite{genxModel} and translate the resulting capacity expansion decisions back into annual \texttt{KPG193} network models and profiles.
The dataset is available from the AGM Center \cite{kpg193cemDownload}.

\begin{figure}[!t]
\centering\includegraphics[width=0.90\columnwidth]{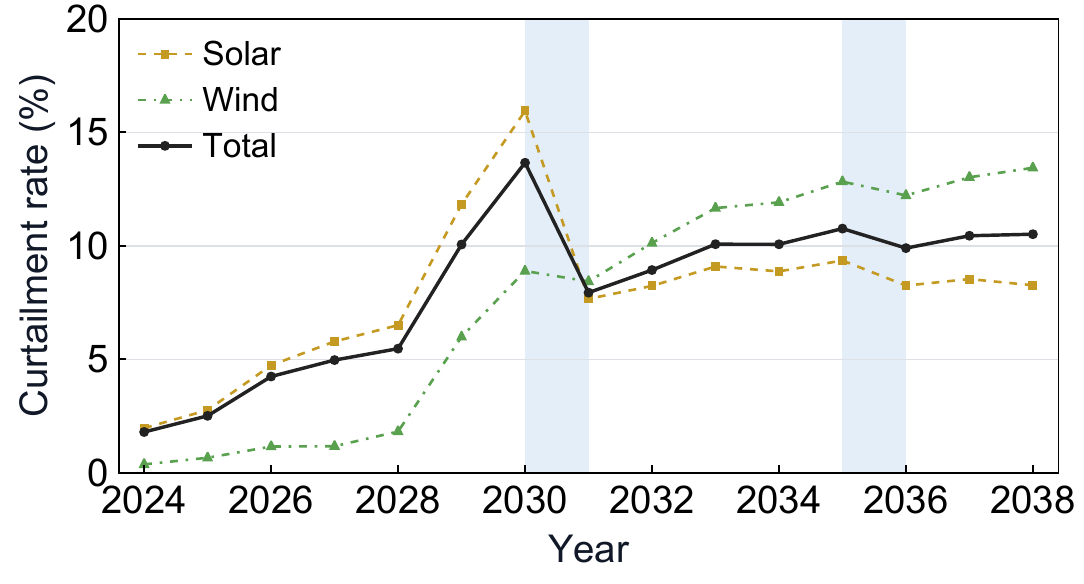}
\caption{Renewable curtailment rates in annual reference grids without BESS, 2024--2038.
Shaded bands span 2030--2031 and 2035--2036; west-coast HVDC links enter service in 2031 and 2036.}
\label{fig:reference-pathways-results}

\end{figure}

\section{Operational Assessment of the \\Reference Expansion Pathway}

Section~II introduced the reference expansion pathway based on official grid plans. Here, we demonstrate operational studies along this pathway, examining how renewable curtailment evolves and how additional BESS mitigates curtailment.

Along this pathway, PV expands in the southwest and wind grows in the east (Fig.~\ref{fig:reference-topology}), supported by the 2031 and 2036 west-coast HVDC links that increase transfer capacity toward northern load centers \cite{kepco11Transmission}. Using \mbox{KPG-RUN} \cite{kpgRun}, we solve daily NCUC problems for each annual grid to a 5\% MIP gap, with initial conditions carried over daily and reset monthly.

The total curtailment rate rises to 13.66\% in 2030 alongside expanding renewable capacity (Fig.~\ref{fig:reference-pathways-results}).
It drops to 7.94\% in 2031 when the first West Coast HVDC link enters service.
Most of this reduction comes from solar generation, consistent with improved transfer capability from the solar-rich southwestern region, causing wind curtailment rate to exceed solar curtailment from 2031 onward.
Curtailment decreases again with the second HVDC link in 2036, but remains at 10.51\% in 2038, indicating a need for additional flexibility.

The 11th BPESD estimates storage requirements to keep annual renewable curtailment near 3\% through 2034, allowing up to 5\% from 2035 onward \cite{bpesd11}.
Based on the plan's 2038 mainland storage requirement, we examine whether 21.25~GW of BESS can reduce curtailment toward the 5\% benchmark.
We allocate this capacity among 48 candidate buses in the 2038 reference grid, keeping non-BESS capacities fixed.
Siting uses eight representative days with continuously relaxed UC to minimize weighted annual operating cost.

BESS power additions $x_b$ are capped at $\overline x_b=1$~GW per bus, with 6~h duration, totaling $x^{\mathrm{tot}}=21.25$~GW.
The 345/765-kV AC transfer limits are scaled to 70\% of their original values.

\begingroup
\predisplaypenalty=0
\begin{subequations}\label{eq:bess-siting}
\begin{align}
\min_{\mathbf x,\mathbf g}\quad&
 \sum_{d\in\mathcal D}w_d C_d(\mathbf g_d),\label{eq:bess-objective}\\
\text{s.t.}\quad&
 \sum_{b\in\mathcal B^{\mathrm{cand}}}x_b
 =x^{\mathrm{tot}},\label{eq:bess-total}\\
&0\le x_b\le\overline x_b,
 \quad b\in\mathcal B^{\mathrm{cand}},\label{eq:bess-site-limit}\\
&\mathbf g_d\in\Omega_d(\mathbf x),
 \quad d\in\mathcal D.\label{eq:bess-operation}
\end{align}
\end{subequations}
\endgroup

Objective~\eqref{eq:bess-objective} minimizes annual operating costs by weighting daily dispatch costs $C_d(\mathbf g_d)$ by $w_d$ ($\sum_{d\in\mathcal D}w_d=365$).
Constraints~\eqref{eq:bess-total}--\eqref{eq:bess-site-limit} enforce the aggregate capacity target and bus-level build limits for additions $\mathbf x=(x_b)$.
The feasible set $\Omega_d(\mathbf x)$ in~\eqref{eq:bess-operation} enforces generator, storage, reserve, and network constraints on the 2038 grid.
Storage begins and ends each representative day at 50\% of energy capacity.

\begin{figure*}[!t]
\centering\includegraphics[width=\textwidth]{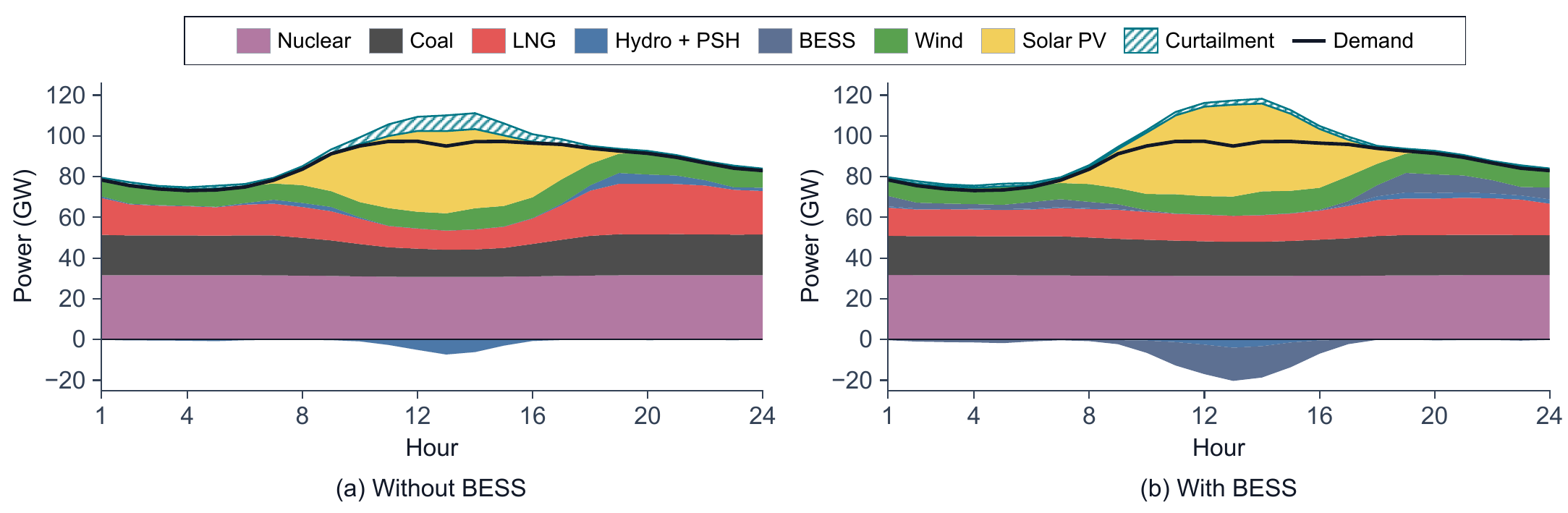}
\caption{2038 annual-mean hourly profiles: (a) without BESS; (b) with BESS.
Hatching shows curtailed power; negative areas show pumping and charging.}
\label{fig:ess2038-hourly-mix}
\end{figure*}

We fix the BESS allocation obtained from~\eqref{eq:bess-siting} and compare operation without and with BESS over all 365 days of 2038 using the daily NCUC model in \mbox{KPG-RUN} under operating assumptions described above.
Adding 21.25~GW of BESS lowers annual renewable curtailment from 10.51\% to 5.20\%, just above the 11th BPESD's 5\% benchmark.
The improvement is greater for solar, whose curtailment rate falls below 1\%, while the wind rate falls only to 10.76\% (Table~\ref{tab:ess2038-curtailment}).
In the annual-mean hourly profiles, midday BESS charging increases solar utilization, while evening discharge reduces the need for LNG ramp-up as solar output declines (Fig.~\ref{fig:ess2038-hourly-mix}).
This case illustrates how researchers can use the reference expansion pathways provided by KPG193-cem to simulate future power system operation and assess the effects of planned storage additions.

\begin{table}[!t]
\caption{Annual Renewable Curtailment Rates in the 2038 System}
\label{tab:ess2038-curtailment}
\centering\paperTableStyle
\setlength{\tabcolsep}{3pt}
\begin{tabular*}{\columnwidth}{@{\extracolsep{\fill}}lrrrr@{}}
\toprule
\multirow{2}{*}{Case}
  & \multirow{2}{*}{\shortstack{Added BESS\\{}[GW]}}
  & \multicolumn{3}{c}{Curtailment rate \textsuperscript{*} [\%]} \\
\cmidrule(l){3-5}
  & & \textbf{Total} & Solar PV & Wind \\
\midrule
Without BESS & 0     & \textbf{10.51} & 8.26 & 13.44 \\
With BESS    & 21.25 & \textbf{5.20}  & 0.93 & 10.76 \\
\bottomrule
\end{tabular*}
\vspace{3pt}\par\raggedright\sffamily\fontsize{7}{8.5}\selectfont
\textsuperscript{*}Rates express curtailed energy as a percentage of
available energy.
\end{table}

\section{Alternative Expansion Pathways}

We compare alternative expansion pathways with seven- and fifteen-year construction lead times for additional nuclear plants beyond the government plan. This reflects the technical lead time \cite{EIA2024CapitalCost} and the realistic lead time in Korea of nuclear power plants. Nuclear planned in the 11th BPESD remain as candidates, isolating only the impact of additional nuclear candidates within the planning horizon.

The CEM optimizes generation and BESS investments within annual stages ($y\in\mathcal Y=\{2024,\ldots,2038\}$) and eight representative days per year ($d \in \mathcal D_y$), while respecting the resource adequacy (RA) and emission constraints in \cite{bpesd11}. Representative days  are selected using K-medoids with forced peak net load and largest ramp down days. 
The model is formulated as follows:
\begin{subequations}\label{eq:aep}
\begin{align}
\min_{\mathbf x,\mathbf g}\quad&
 I(\mathbf x)+O(\mathbf x,\mathbf g),\label{eq:aep-objective}\\
\text{s.t.}\quad&
 \mathbf x\in\mathcal X,\label{eq:aep-investment}\\
&A_y(\mathbf x)
 \ge(1+\mu_y)L_y^{\mathrm{peak}},
 \quad y\ge2025,\label{eq:aep-adequacy}\\
&B_y(\mathbf g)\le\overline E_y,
 \quad y\in\mathcal Y,\label{eq:aep-emissions}\\
&\mathbf g_{yd}\in\Omega_{yd}(\mathbf x),
 \quad d\in\mathcal D_y,\ y\in\mathcal Y.\label{eq:aep-operation}
\end{align}
\end{subequations}
Here, $\mathbf x$ represents the first-stage investment decisions and $\mathbf g$ second-stage hourly operating decisions.
Investment decisions cover generation and BESS additions, retirements and retrofits.
The set $\mathcal X$ enforces non-negativity, bus-level build limits and candidate lead times.

The investment cost $I(\mathbf x)$ is the discounted value of annualized investment costs within the horizon.
The operating cost, including fixed O\&M costs and fuel costs, is represented as
\[
\begin{aligned}
O(\mathbf x,\mathbf g)
 &=\sum_{y\in\mathcal Y}\delta_y\Bigl[F_y(\mathbf x) +\sum_{d\in\mathcal D_y}w_{yd}C_{yd}(\mathbf g_{yd})\Bigr],
\end{aligned}
\]
where $\delta_y$ is the discount factor at a 6\% discount rate, $F_y$ is annual fixed O\&M and $C_{yd}$ is daily operating cost including startup costs.

RA constraint \eqref{eq:aep-adequacy} is enforced, where the accredited capacity $A_y(\mathbf x)$ should be greater than the product of the peak demand $L_y^{\mathrm{peak}}$ considering reserve margin $\mu_y$. Capacity accreditation follows the 11th BPESD \cite{bpesd11}, assigning full credits to thermal generators and using peak period capacity factors for PV and wind.
The annual expected CO2 emissions $B_y(\mathbf g)$ are kept below the interpolated governmental goals $\overline E_y$.
The set $\Omega_{yd}$ restricts $\mathbf{x,g}$ within power balance, transport flows, relaxed UC, ramping, upward and downward reserves, and BESS operation constraints.
The 345/765-kV AC line limits are scaled to 70\% of their original values. Cyclic UC and BESS operation constraints are enforced.

\begin{figure}[!t]
\centering\includegraphics[width=\columnwidth]{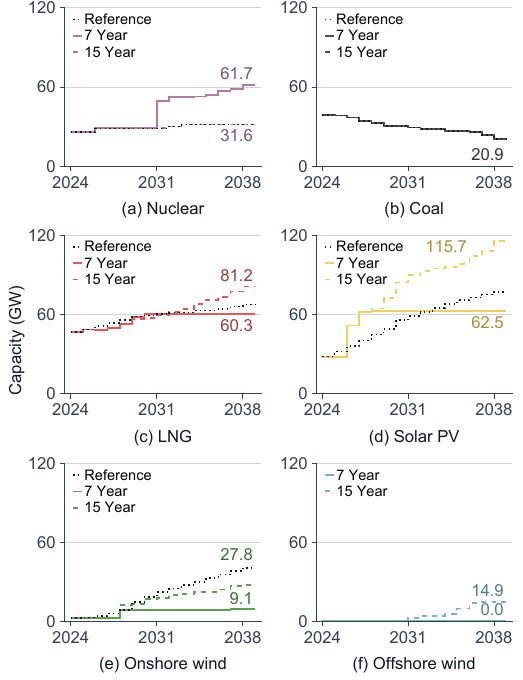}
\caption{Annual installed generation capacities of the reference expansion pathway and alternative expansion pathways with seven- and fifteen-year lead times for additional nuclear candidates.
Solid and dashed colored lines denote the seven- and fifteen-year cases, respectively. The black dotted line visualizes the reference expansion pathway.
Labels show 2038 capacities in GW. Wind resources in the reference pathway are aggregated as onshore wind.}
\label{fig:alternative-pathways-results}
\end{figure}

Additional nuclear capacity enters in 2031 under the seven-year lead time, reaching a total of 61.7~GW by 2038 (Fig.~\ref{fig:alternative-pathways-results}(a)).
Under the fifteen-year lead time, the earliest additional commissioning is beyond the horizon, leaving 31.6~GW in 2038.
To meet the same emissions caps and RA requirements, LNG, solar PV and wind are built alternatively (Fig.~\ref{fig:alternative-pathways-results}(c)--(f)).
Solar PV reaches 115.7~GW versus 62.5~GW in the seven-year case, and offshore wind enters the expansion mix. 
Overall, while this trajectory generally aligns with the reference pathway, it deploys extra solar PV and LNG to maintain RA feasibility in place of planned resources omitted from the dataset.

Consequently, the net present total system cost rises by 12.4\%, from KRW~354.04 trillion in the seven-year case to KRW~397.97 trillion in the fifteen-year case.
Both investment and operating costs increase with the shift toward LNG and renewable capacity.
Under realistic nuclear lead times, the CEM precludes additional nuclear commissioning within the horizon, requiring a more costly alternative portfolio. Properly assessing such long lead-time resources needs adoption of
longer-term planning horizon that encompasses both construction and subsequent operations.

\section{Conclusion}

\texttt{KPG193-cem} provides an integrated framework for evaluating power system expansion and future grid operations across 2024--2038. First, it establishes a reference expansion pathway by translating Korea's official generation and transmission plans into annual 193-bus grids with hourly profiles. Second, it supplies bus-level candidate parameters and policy constraints to explore alternative expansion pathways. The illustrative studies demonstrate both operational assessments and pathway comparisons, supporting reproducible analyses of future system configurations.

\bibliographystyle{IEEEtran}
\bibliography{references}
\end{document}